**UMZEIT I**

# Evolution toward Temporal Continuity

*From the nerve net to the predictive cerebro-cerebellar brain: how one predictive timing computation — attention — scaled across deep time, binds a growing repertoire of interactive capabilities into continuous movement, perception, and thought*

*"Ay fleeth the tyme; it nyl no man abyde"* (Ever flees the time; it will wait for no man). Geoffrey Chaucer's 1395 Clerk's Tale.

*Running title: Evolution toward temporal continuity*

Jamshid Ghajar, MD, PhD, FACS · Brain Trauma Foundation

Brain Trauma Foundation, 1300 El Camino Real, Suite 100 Menlo Park, CA 94025
Correspondence: jam@umzeit.com ORCID: 0009-0000-8927-6545

Umzeit series — how the brain adapts to biological time in pursuit of temporal continuity: Evolution, Sleep, Consciousness and Disorders: an evidence-based hypothesis

## Abstract

It is postulated that nervous systems evolved not merely to react but to anticipate, compensating for the delays that separate sensing from acting in a world that does not wait. A single computation, the construction of temporal continuity through predictive interpolation across discrete sensory samples, is proposed to have organized the evolution of brains from the diffuse nerve net of *Hydra* to the human cerebro-cerebellar system.

As the repertoire of movement and cognition capabilities expands, the interactions among them grow combinatorially, and coordinating them in real time becomes a timing problem of escalating difficulty. The cerebellar granule-cell scaffold and its expanding forebrain connectivity may be the substrate that meets this demand.

Attention is identified with this predictive process: it fills the gaps between fragmented present-past samples to produce continuous movement, perception and thought. Mediated by the cerebellum, it reduces the variability of sensorimotor interaction, and smoothness is the result; its failure appears as variability and dysmetria. Play from birth to puberty is proposed to build the granule-cell connectivity on which this predictive timing depends. On this view, the evolutionary trajectory of attention is the trajectory of temporal continuity itself (Figure 1).

The brain never has access to the present. As the epigraph puts it, time waits for no one (Chaucer, c. 1395/2008). Phototransduction, synaptic relays and conduction impose delays of tens to hundreds of milliseconds, so the brain receives only a recent past. Sensory acquisition is also not continuous: it is sampled in discrete cycles rather than streamed. An animal acting on this fragmented, delayed image would act on a world that has already moved. Both the cost of the lag and the extrapolation that offsets it can be demonstrated directly in perception (Nijhawan, 1994).

How, then, does behavior remain synchronized with the world? It is postulated that the solution is not faster wiring alone but prediction and interpolation: internal models estimate the near-future state of sensory input and fill the gaps between samples, so that behavior is aligned with where the world will be rather than where it last appeared (Ghajar and Ivry, 2009). Continuity of a tracked object, of a limb trajectory or of a train of thought is the behavioral signature of this process; its failure is jerkiness, dysmetria and increased sensorimotor variability. It is further hypothesized that the evolutionary elaboration of the nervous system is, at its core, the elaboration of this capacity to adapt to time. Three questions organize what follows. Why did prediction require a center? Why did vertebrates acquire a dedicated timing organ? And over what span can prediction hold the present together?

## Cephalization and Directional Prediction

Why should prediction require a center? To anticipate where something will be requires a coordinate system, and a coordinate system requires an origin. *Hydra* and other cnidarians have a diffuse nerve net of a few thousand neurons with no centralized integrator (Bosch et al., 2017; Northcutt, 2012), and the radially symmetric body plan has no front end from which direction could be measured and no egocentric reference. Behavior is essentially reflexive and small in repertoire. Machine-learning analysis of freely behaving *Hydra* resolves a stable set of six basic behaviors (silent, elongation, tentacle swaying, body swaying, bending and contraction), with feeding and somersaulting built as compound sequences from them (Han et al., 2018). This is not a simplified repertoire awaiting neural expansion but the complete set that a radial architecture permits. There is coordination but no anticipation, because no future state is represented against which to synchronize. A radially symmetric organism has no intrinsic “ahead”: any point on its circumference may meet the world first, a consequence of body geometry rather than neural complexity. Whole-nervous-system calcium imaging refines rather than overturns this picture. *Hydra* contains anatomically non-overlapping functional networks tied to specific behaviors (Dupre and Yuste, 2017), but these are behavior-selective nets distributed through a radial body, not a cephalic integrator from which a trajectory could be projected.

Bilaterian cephalization solves the problem through the body plan itself (Arendt et al., 2016; Northcutt, 2012). Neurons condense into paired ganglia and longitudinal cords, as in the flatworm (Sarnat and Netsky, 1985), concentrating sensory processing at the leading end and permitting directed, sequenced movement. The anterior–posterior axis defines a direction, and the cephalic concentration of sensory neurons defines an origin. With a front end comes temporal ordering (what the head encounters, the body will encounter later) and a natural prediction horizon, set by the delay between sensory acquisition and motor response. Every later timing innovation, and every later capability, is built on this floor.

The next grade adds internally generated timing. Central pattern generators, circuits that produce rhythmic output without rhythmic input, free locomotion, respiration and feeding from moment-to-moment sensory triggering (Marder and Bucher, 2001). In arthropods, the mushroom body and central complex support learned associations and spatial orientation. The insect mushroom body is a convergent expansion-recoding architecture: a large population of small Kenyon cells sparsely re-represents its input, in a manner structurally analogous to the cerebellar granule layer (Farris, 2011; Litwin-Kumar et al., 2017; Modi et al., 2020). The behavioral consequence is a markedly larger action set; unsupervised mapping of freely moving *Drosophila* resolves more than 100 distinguishable stereotyped states (Berman et al., 2014). The same computational motif for precise timing thus appears independently wherever fast, coordinated behavior is at a premium.

## The Cerebellum: A Dedicated Timing Organ

Why did vertebrates acquire a dedicated timing organ? Lampreys possess a cerebellum-like hindbrain structure, and both lamprey and hagfish embryos develop a rhombic lip, the source of the gnathostome cerebellum, which places this developmental groundwork before the cyclostome–gnathostome split (Sugahara et al., 2016). In jawed fishes the true cerebellum, with its distinct granule layer, is fully established (Bell et al., 2008). Its circuit is strikingly uniform across vertebrates (mossy-fiber input, an enormous population of granule cells, parallel fibers and Purkinje output), and this uniformity is the anatomical basis for a single, general computation (Marr, 1969; Albus, 1971). The cerebellum operates as an adaptive forward model that predicts the sensory consequences of action and corrects error before it accumulates (Ito, 2008; Wolpert et al., 1998). What separates the true cerebellum from the cerebellum-like structures that preceded it is the inferior olive. Cerebellum-like circuits act as adaptive filters that cancel self-generated sensory signals; the climbing-fiber error signal supplied by the olive allowed the cerebellum to calibrate and directly control movement (Dean and Anderson, 2026). Paulin (1993) described the cerebellum as a neural analogue of a tracking filter for movement in time, and it remains the structure most consistently implicated in sub-second interval timing (Ivry and Spencer, 2004). Anticipation thus becomes the function of a specialized organ rather than a diffuse property, and the interpolation process of Figure 2 acquires dedicated hardware.

### Granule-Cell Expansion Coding as a Temporal Substrate

Why so many granule cells? The cerebellum contains the large majority of all neurons in the vertebrate brain, overwhelmingly granule cells (Herculano-Houzel, 2009). Theory accounts for the excess: a vast layer of small cells performs expansion recoding, re-representing a modest mossy-fiber input in a large, sparse, high-dimensional space (Marr, 1969; Albus, 1971; Litwin-Kumar et al., 2017). Random, sparse granule-cell codes maximize the number of patterns a downstream Purkinje cell can learn to separate. Granule-cell activity also spans time: population dynamics form a temporal basis that allows the circuit to associate events across delays and to generate precisely timed predictions (Yamazaki and Tanaka, 2007). The granule layer may therefore be considered the physical scaffold for temporal continuity. The more of it there is, the more streams can be predicted and bound at once, and the finer the timing.

### Cerebro-Cerebellar Loops

In amniotes the cerebellum becomes progressively coupled to an expanding forebrain. Closed cerebro-cerebellar loops link cerebellar output through the thalamus to cortex and back, extending forward-model prediction from movement to perception and cognition (Ramnani, 2006; Bostan and Strick, 2018). This connectivity has expanded fastest in the lineages with the most flexible behavior. The lateral cerebellum is disproportionately enlarged in apes and humans, and cerebellar and cortical neuron numbers scale in tight coordination across primates (Balsters et al., 2010; Barton and Venditti, 2014; Smaers et al., 2018). Birds reach high sensorimotor precision by the same motif along a separate route, with a very large, highly foliated cerebellum supporting flight (Iwaniuk et al., 2007). The human brain holds about four times as many neurons in the cerebellum as in the neocortex, most of them granule cells (Herculano-Houzel, 2009): an extensive timing scaffold coupled to an expanded predictive forebrain, with a very large repertoire of capabilities to bind.

### The Combinatorial Demand of Interacting Capabilities

As neural organization increases, so does the number of distinct capabilities an organism commands, from six basic behaviors in *Hydra* to the vast motor and cognitive repertoire of a human. These capabilities do not act in isolation. Locomotion must be coordinated with gaze, gaze with reaching, reaching with object prediction, and all of these with an ongoing cognitive goal. The number of interactions among capabilities grows combinatorially rather than linearly, so that doubling the repertoire far more than doubles the coordination load. A brain that commands many capabilities must therefore solve a timing problem of escalating difficulty: keeping many interacting sensory, motor and cognitive streams synchronized, moment to moment, within a single coherent present-past.

The granule-cell scaffold is suited to this problem. Expansion recoding supplies a high-dimensional temporal basis in which many streams can be represented, predicted and interpolated in parallel without interference (Marr, 1969; Yamazaki and Tanaka, 2007; Litwin-Kumar et al., 2017), and cerebro-cerebellar loops extend the same operation from the limbs to perception and thought (Ramnani, 2006; Schmahmann et al., 2019). The behavioral output of meeting this demand is smoothness, continuity across all interacting channels at once, quantified in movement as a low-variance, minimum-jerk trajectory (Flash and Hogan, 1985). Temporal continuity, in this account, is the successful and ongoing temporal integration of a growing repertoire. More capabilities create more interactions and more demand for interpolation; when the predictive scaffold meets that demand, continuity is high. When it cannot, through injury, fatigue or developmental difference, the result is dysmetria: fragmented, jerky, high-variance output in whichever channels lose synchrony.

## Synthesis: The Evolution of Sensorimotor Temporal Continuity

The preceding sections trace one thread across roughly 700 million years: a nervous system that begins by reacting and ends by predicting. The pressure behind this transition is combinatorial: each capability added to a repertoire multiplies, rather than adds to, the burden of keeping everything in time with everything else. The argument has two halves that are usually studied apart. One is anatomical: the timing hardware, and how much of it a lineage has. The other is behavioral: how much there is to keep in time, and how well it is kept.

Do the two halves move together? Figure 1 places both in a single view. It is not a claim that neuron counts cause behavioral repertoires, nor a phylogenetic reconstruction; the taxa are contemporary tips arranged by grade of organization. It is a compatibility check. If temporal continuity is the behavioral expression of a scaling timing substrate, the substrate and continuity curves should rise together across grades, and so should the capability repertoire that creates the demand. The figure plots three quantities against the ordered grade axis:

- Teal curve: the sensorimotor temporal continuity index, a measure of how smoothly, and how predictively rather than reactively, an animal’s interacting channels are held in register. It runs from reflexive, through rhythmic and sensorimotor-timing regimes, to predictive continuity.
- Bold figures above each node: the capability index, the repertoire of distinct movement and cognition capabilities whose interaction generates the timing demand (see Construction of the Capability Index and Table 1).
- Rust curve: the neuronal substrate on a log scale, dominated by cerebellar granule cells.

The three quantities track one another, and the cerebellar granule layer appears, at the teleost, at the grade where continuity begins its steepest rise. Continuity is therefore proposed to be the behavioral expression of the timing substrate as it scales to bind a growing repertoire. Co-variation is not causation, and the Summary states which parts of the figure are measured and which are constructed.

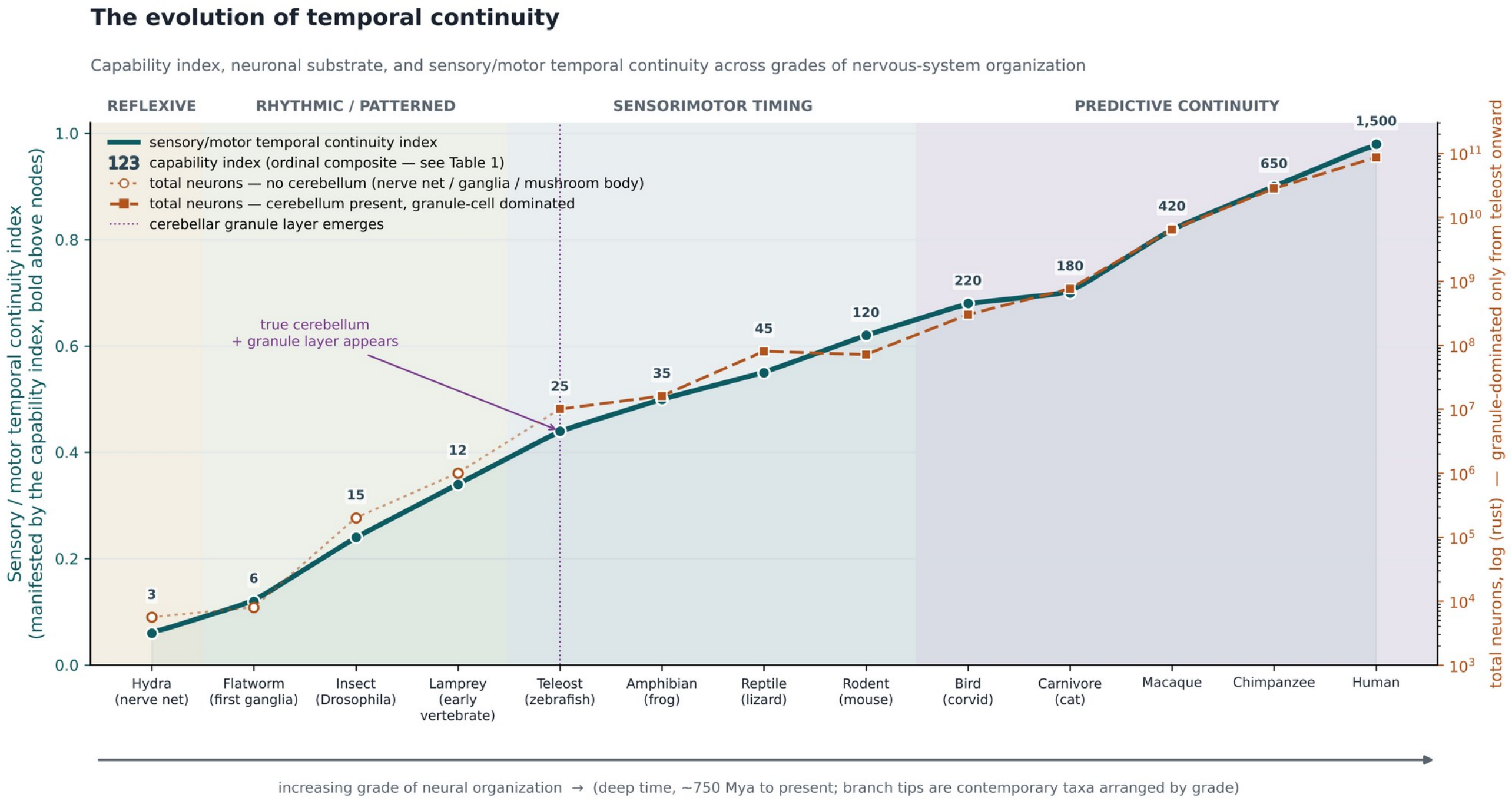

**Figure 1.** *The sensory/motor temporal continuity index (teal), the capability index (bold figures above nodes), and the neuronal / cerebellar-granule substrate (rust, log scale) plotted against grade of neural organization. Continuity rises through four regimes — reflexive, rhythmic/patterned, sensorimotor-timing, and predictive — as capability repertoire, granule-cell scaffold, and cerebro-cerebellar connectivity co-expand from Hydra to human. The continuity index and capability index are ordinal constructs, not measured cross-species quantities (see Construction of the Capability Index and Table 1); neuron counts are order-of-magnitude estimates; branch tips are contemporary taxa arranged by grade, not a single ancestral lineage.*

## Construction of the Capability Index

Is there a measured, cross-species count of movement and cognition capabilities? There is not, and the capability index should not be read as one. What exists are species-specific quantifications of repertoire from unsupervised segmentation of continuous behavior (the anchors in Table 1), and two features of this literature determine how the index must be built. First, counts depend on method and granularity: the same *Hydra* dataset yields 6 basic behaviors, 8 annotated types, 10 unsupervised regions or 260 fine motif regions (Han et al., 2018). Second, raw counts are neither commensurable across species nor monotonic with grade. Unsupervised mapping gives *Drosophila* more than 100 stereotyped states (Berman et al., 2014), whereas motion sequencing gives the mouse about 60 syllables (Wiltschko et al., 2015), which would place the fly above the mouse. A curve built from published counts would reflect methodology, not nervous systems.

What scales with neural organization is not how many actions exist but how many concurrent sensorimotor processes must be held in register at once to produce temporally continuous movement.

The more than 100 states of the fly run largely in sequence, with shallow nesting; a human coordinates posture, locomotion, gaze, bimanual manipulation, speech and a maintained cognitive goal concurrently and in deep nesting. This is the quantity that generates the combinatorial demand described above, and the quantity the index tracks.

> **Construction rule.** The capability index is an ordinal composite, not a measurement. Each taxon is scored on (i) the documented or inferred size of its action repertoire, (ii) the number of channels requiring concurrent temporal coordination and (iii) the hierarchical depth over which they must stay in register. Published counts anchor (i) at order-of-magnitude resolution only for *Hydra*, *Drosophila* and the mouse; every other taxon in Figure 1 is an informed ordinal placement, and (ii) and (iii) are ordinal throughout. The figures order the taxa; spacing and ratios carry no meaning. A genuine test would require one segmentation method applied at matched timescales across all taxa. That test has not been done; the figure motivates it rather than reports it.

Table 1. Capability index: published anchors and the ordinal components from which the composite is built. Final column gives the figures plotted in Figure 1.

| Taxon | Published repertoire anchor (method) | Concurrent streams | Hierarchical depth | Capability index |
| --- | --- | --- | --- | --- |
| Hydra | 6 basic behaviors; 8 annotated types; 10 unsupervised regions (Han et al., 2018 — SVM / t-SNE) | 1 | 1 | **3** |
| Flatworm | no unsupervised count published | 1 | 1 | **6** |
| Drosophila | greater than 100 stereotyped states (Berman et al., 2014 — t-SNE / watershed) | 2 | 2 | **15** |
| Teleost | no comparable count published | 2 | 2 | **25** |
| Mouse | ~60 syllables, ~300 ms each (Wiltschko et al., 2015 — AR-HMM) | 3 | 3 | **120** |
| Corvid | no comparable count published | 3 | 4 | **220** |
| Macaque | no comparable count published | 4 | 4 | **420** |
| Human | no comparable unsupervised count published | 6+ | 5+ | **1,500** |

Note. Anchors are not mutually commensurable: Han et al. (2018) resolve 6 basic Hydra behaviors by supervised classification; Berman et al. (2014) resolve greater than 100 Drosophila states by t-SNE and watershed segmentation of postural dynamics; Wiltschko et al. (2015) resolve ~60 mouse syllables by an autoregressive hidden Markov model on 3-D pose. No equivalent whole-repertoire count has been published for primates or humans. “Concurrent streams” and “hierarchical depth” are ordinal grades, not counts.

## Temporal Continuity and Energy Efficiency

Does temporal continuity also conserve energy? The nervous system treats metabolic cost as a quantity to be minimized. When a robotic exoskeleton made a different step frequency the least costly, people walking in it shifted to that new frequency within minutes, even though the change saved less than 5% of their energy (Selinger et al., 2015), and the effort of a movement appears to be represented through its metabolic cost (Shadmehr et al., 2016). As a novel reaching task is learned and error falls, net metabolic power drops by about 20%, together with muscle activity and co-contraction (Huang et al., 2012). Motor learning optimizes stability, accuracy and efficiency together, adjusting feedforward commands so that co-contraction falls as prediction improves (Franklin et al., 2008).

The same economy applies inside the brain. Signaling dominates the energy budget of grey matter, which favors codes in which only a small fraction of neurons is active at once (Attwell and Laughlin, 2001). In human cortex the cost of a spike may limit substantial concurrent activity to fewer than 1% of neurons, a constraint that itself calls for a selection mechanism such as attention (Lennie, 2003). In the cerebellar cortex, most signaling energy is spent by neurons other than Purkinje cells, chiefly on resting potentials and postsynaptic receptors (Howarth et al., 2012). The granule-cell scaffold is therefore an expensive tissue, and its expansion across evolution is an energy investment as well as a computational one.

It is proposed, though not yet established, that smooth, predicted movement is economical movement and that this investment repays itself. Jerky movement departs from the minimum-jerk trajectories of skilled reaching (Flash and Hogan, 1985) and carries the cost of repeated corrective accelerations and of the co-contraction used to stiffen a limb when timing is uncertain. A forward model that predicts the sensory consequence of an action also spares the corrective signaling that an unpredicted error would require. Predictive timing may therefore have been selected for energy savings as well as accuracy, and its failure in dysmetria would be metabolically costly as well as clumsy. Direct comparisons of the metabolic cost of jerky and smooth execution of the same movement are scarce, so the link is offered as a testable prediction: at matched accuracy, greater trial-to-trial timing variability should carry a higher metabolic cost.

## Attention as Predictive Interpolation

What links movement, perception and thought? The forward model that smooths a reaching movement also smooths a tracked visual target and, extended through cerebro-cerebellar loops, the sequencing of thought. It is postulated that movement, perception and cognition are not three functions but one computation (predict, time, interpolate, correct) expressed in three domains, differing only in what the output drives (Ito, 2008; Sokolov et al., 2017; Schmahmann et al., 2019).

> It is further postulated that attention is this predictive interpolation, not a separate module alongside perception and action. Attention takes the fragmented present-past samples delivered by discrete sensory sampling and interpolates across the gaps to construct a continuous present of perception, movement and thought. Its fidelity is the temporal precision of prediction, and it can be measured. Gaze–target synchronization during continuous circular visual tracking quantifies predictive timing in the intact human and separates preserved spatial prediction from impaired predictive timing (Ghajar and Ivry, 2008, 2009; Maruta et al., 2013).

Attention, on this view, works by reducing variability. In visual cortex it makes single-neuron responses more reliable from trial to trial (Mitchell et al., 2007), and most of its benefit to the population signal comes from reducing correlated fluctuations between neurons (Cohen and Maunsell, 2009). The cerebellum does the same for timing. What stresses this timing is the speed of interaction. When a moving target is tracked, the scatter of retinal error grows in proportion to target velocity and the smooth component of pursuit falls further behind (Collewijn and Tamminga, 1984); each increase in the frequency of a circling target leaves less time per cycle in which to predict. In circular tracking, smooth-pursuit gain falls as target frequency rises from 0.33 to 0.67 Hz and differs more from person to person at the higher frequencies; patients with persistent postconcussion symptoms fall off at 0.4 Hz, a frequency most healthy adults still track well (Maruta et al., 2017a). Cerebellar damage increases the variability of produced intervals (Ivry and Keele, 1989) and lowers pursuit gain across target frequencies (Waterston et al., 1992). Circle drawing continued at 800 or 550 ms per cycle after a pacing metronome stops is spared (Spencer et al., 2003), but there the drawer’s own movement sets the timing. In tracking, and in interaction with the world, the target sets it, at a speed of its own: a ball arrives, a rope turns, a word begins. It is postulated that attention, mediated by the cerebellum, reduces the trial-to-trial variability of these sensorimotor interactions, and that smoothness of movement and continuity of perception are what reduced variability looks like from outside. Its failure is correspondingly seen as increased variability, in gaze–target timing after concussion (Maruta et al., 2010) and in the asynchrony proposed for disorders of attention (Ghajar and Ivry, 2009).

The shared failure mode supports this view: dysmetria of movement and dysmetria of thought are the same deficit in different domains (Schmahmann et al., 2019). In perception, discrete ~10-Hz sampling is interpolated into continuous motion (VanRullen, 2016). Figure 2 summarizes the proposed architecture, and Figure 3 shows it operating on visual input.

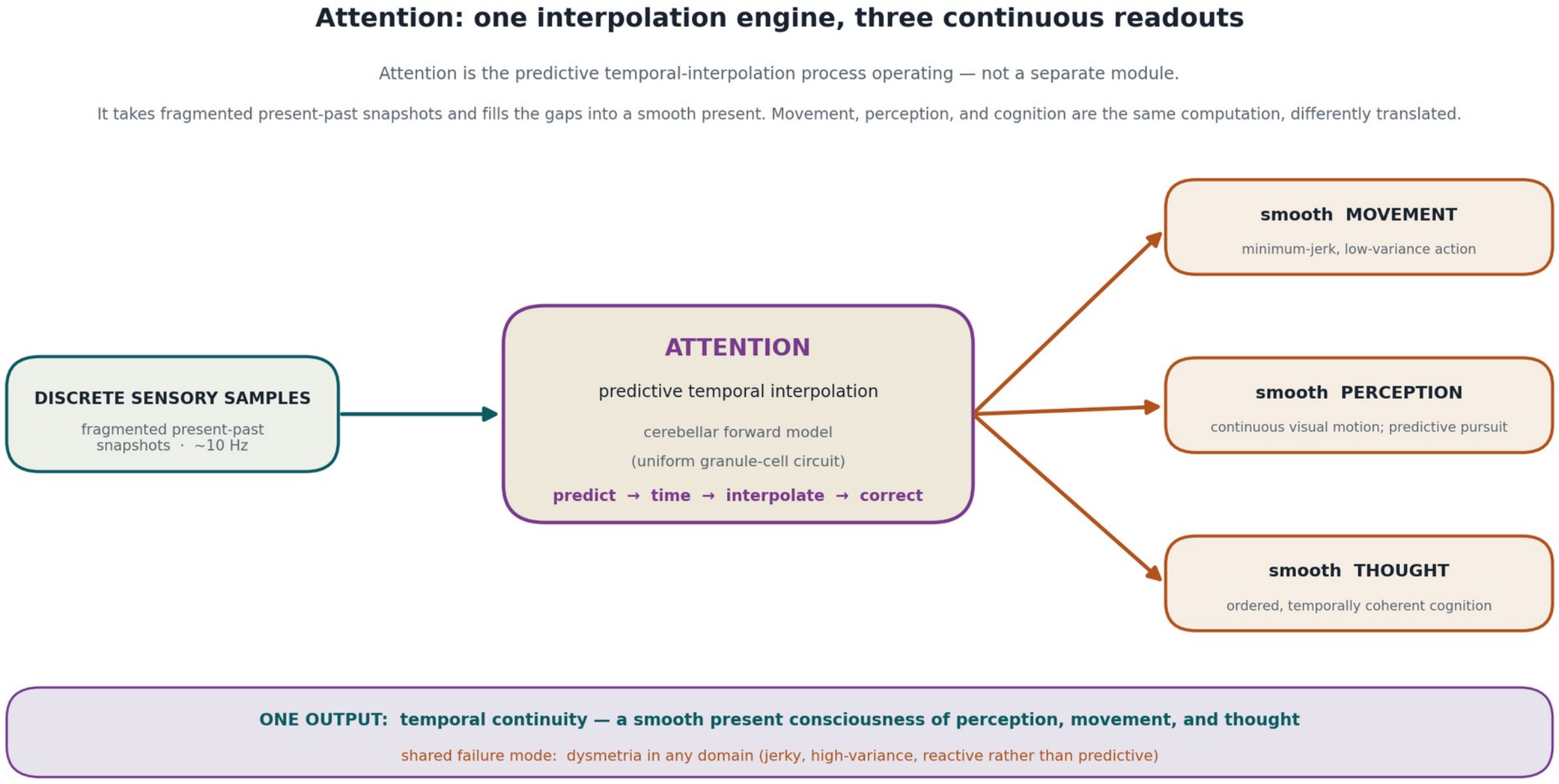

**Figure 2.** *Attention as one interpolation engine with three continuous readouts. A cerebellar forward model (the uniform granule-cell circuit) takes discrete, fragmented, ~10 Hz-sampled sensory snapshots and interpolates across the gaps — predict, time, interpolate, correct — producing smooth movement, smooth perception, and smooth thought. The universal output is temporal continuity, a smooth present consciousness; the universal failure is dysmetria in any domain.*

## Discrete Sensory Sampling

Vision allows this process to be examined directly, and the first observation is that input arrives in discrete samples rather than a stream. Alpha-band activity at ~10 Hz defines discrete perceptual moments (VanRullen, 2016), and the phase of this rhythm before a stimulus predicts whether a threshold stimulus is detected (Busch et al., 2009). Faster individual alpha predicts finer temporal resolution, with two stimuli inside one cycle fused into a single event (Samaha and Postle, 2015). Occipital GABA tracks alpha peak frequency and visual temporal resolution (Baumgarten et al., 2018), and the rate is under top-down control, slowing when a task demands integration and rising when it demands segregation (Wutz et al., 2018). The relation is causal: transcranial alternating current stimulation (tACS) over extrastriate cortex at individual alpha frequency plus 2 Hz improves temporal segregation, whereas slower stimulation degrades it (Santoni et al., 2025).

Attention follows the same sampling. Two targets presented within ~100 ms are processed as one attentional episode (lag-1 sparing), a boundary that matches the alpha-defined perceptual window (Dux and Marois, 2009; Goodbourn et al., 2016). Sampling rate and attentional selection may therefore be one clock rather than two, which would explain why ~100 ms recurs in each mechanism described below.

## Temporal Interpolation

Sampling alone would produce flicker. Continuity requires that the gaps be filled, and the visual system fills them predictively. Apparent motion activates retinotopic locations in V1 along the motion path where no stimulus was presented, an active interpolation across the 90–110-ms gap between samples mediated by feedback from hMT+/V5 to V1 (Muckli et al., 2005). The same operation runs ahead of the world as well as between samples.

Position representations in early visual cortex align with the extrapolated real-time position of a moving object rather than its delayed retinal position, cancelling the 80–100-ms processing lag (Johnson et al., 2023).

Corollary discharge provides a clear example. Each saccade would otherwise smear and displace the image. Before each one, an efference copy of the motor command travels from the superior colliculus through the mediodorsal thalamus to the frontal eye field, arriving about 100 ms before saccade onset, in advance of a disruption that has not yet occurred (Sommer and Wurtz, 2008; Cavanaugh et al., 2016). Human single-unit recordings show that this discharge inhibits firing in mnemonic structures around each movement (Katz et al., 2022), and object identity is carried across the gap by trans-saccadic integration (Melcher and Colby, 2008; Wurtz, 2008). The percept that spans the saccade is thus constructed from a prediction issued before the sample was lost, not from any sample taken during it.

The cerebellum calibrates this loop. MSTd neurons begin discharging on average 103 ms after pursuit onset, a latency that marks their activity as efference copy rather than visual drive, and 54% of pursuit-related MSTd neurons change within the first 100 ms in step with adaptive changes of initial pursuit (Ono and Mustari, 2012). Cerebellar timing therefore directly modulates the cortical mechanism that bridges the delay. MST also remaps the memory trace of visual motion across saccades (Inaba and Kawano, 2014), and two parallel pathways, MST to DLPN and FEF to NRTP, carry cortical signals to the cerebellum, which returns efference copy to MST (Thier and Ilg, 2005; Ilg and Thier, 2008; Barnes, 2008). Discrete sampling, interpolation, saccadic stabilization and extrapolation may thus be four aspects of one predictive timing system, calibrated in the ~100-ms range.

What single operation underlies these mechanisms? Temporal integration is the process by which sensory systems combine, average and join discrete samples of incoming data over a defined window, typically about 40 to 100 ms. Without it, perception would be a jittery sequence of disjointed snapshots, like life seen under a fast strobe. This is the experience reported by patients with akinetopsia, who see moving objects as freeze frames that jump from place to place (Browne et al., 2025). The window is not a limitation that the brain works around; it is the means by which continuity is produced. Its appearance across otherwise unrelated fields (Table 2) suggests that one process is being described repeatedly under different names. When the motion-processing stage that builds continuity is damaged, the strobe becomes everyday experience; the clinical, lesion and stimulation evidence is summarized in Table 3.

Table 2. Temporal continuity described independently across five domains — the same integration window seen through different disciplinary vocabularies.

| Term | Domain | Definition and relevance |
| --- | --- | --- |
| **Persistence of vision** | *Visual psychophysics* | A visual image persists for a fraction of a second after its stimulus is removed, bridging the gap between discrete frames (Coltheart, 1980). It removes flicker between film frames but does not by itself produce perceived motion, which depends on the apparent-motion mechanism in the next row. |
| **Phi phenomenon** | *Gestalt psychology* | Continuous, smooth motion is perceived between separate, successive stationary objects presented in rapid sequence (Wertheimer, 1912). |
| **Temporal trace learning** | *Computational neuroscience* | A learning rule by which the visual system exploits temporal continuity to build invariant object representations as objects smoothly move or rotate (Földiák, 1991; Wallis and Rolls, 1997). |
| **Smooth pursuit** | *Oculomotor control* | The eye-movement system that tracks a moving object continuously and smoothly, without the jumpy interruptions of saccades (Lisberger, 2010; Barnes, 2008). |
| **Specious present** | *Philosophy of mind* | The brief interval experienced as “now” — not a durationless point but a continuous, temporally extended block of consciousness (James, 1890). |

Table 3. Akinetopsia: when the motion-integration stage is damaged, continuous vision breaks into frames.

| Evidence | Source | Finding |
| --- | --- | --- |
| **Classic case (L.M.): bilateral lateral temporo-occipital damage** | *Zihl et al., 1983* | No impression of movement in depth; motion seen only in the central field and only below about 10 deg/s; no apparent (phi) motion and no motion aftereffect. Static vision and auditory and tactile motion were spared. |
| **Follow-up of L.M.** | *Rizzo et al., 1995* | Global motion and direction could still be detected but broke down at moderate levels of visual noise; long-range apparent motion was defective. |
| **Unilateral stroke (50 patients, 85** | *Vaina et al., 2001* | Lesions of the human MT/V5–MST region raised thresholds for global-motion direction in the |

| Evidence | Source | Finding |
| --- | --- | --- |
| **controls)** | | opposite visual field; the deficit was an inability to filter out dynamic noise. |
| **Focal cortical lesions (23 patients)** | *Billino et al., 2009* | Motion deficits were common and often limited to one motion type (translation, heading from radial flow, or biological motion). |
| **Electrical stimulation during awake surgery** | *Becker et al., 2013* | Stimulating human MT or MST abolished perception of global motion; MST stimulation affected both visual fields. |
| **Systematic review (25 clinical and 27 stimulation cases)** | *Browne et al., 2025* | Moving objects are seen as disjointed jumps or freeze frames; V5/MT is central; most clinical cases follow stroke or neurodegenerative disease, and lesion cases tend to resist treatment. |
| **MT/MST lesions in macaques** | *Rudolph and Pasternak, 1999* | Motion deficits partly recovered with extensive training in the affected field, but extracting motion from noise remained impaired. |

Temporal integration serves two roles within one window. It acts as a sensory filter, smoothing rapid visual noise in area MT, and as a motor memory, retaining tracking velocity through the cerebellar loops described above. Together these functions prevent jerky movement and allow the oculomotor system to hold a continuous, steady track on a moving target. Filter and memory may be the same integration window read once on the sensory side and once on the motor side, as the single-process account of Figure 2 predicts. Figure 3 illustrates the process.

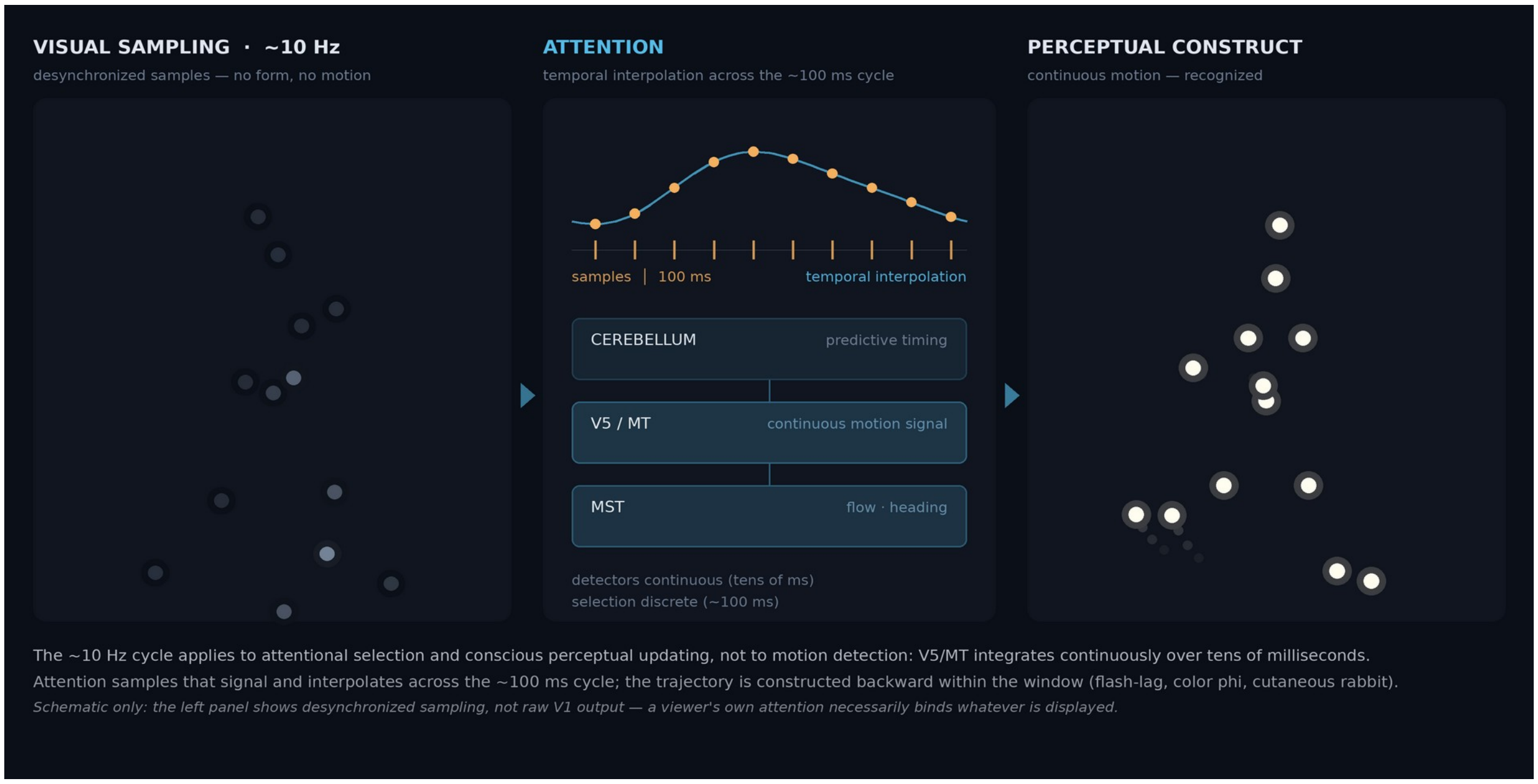

**Figure 3.** *Attention sampling to smooth motion — still frame from the accompanying animation. Left: raw visual sampling at ~10 Hz yields asynchronous, desynchronized snapshots with no stable form and no motion (this panel shows desynchronized sampling, not raw V1 output). Center: attention performs predictive temporal interpolation across the ~100 ms inter-sample gap, supported by cerebellar timing, V5/MT, and MST. Right: the interpolated sequence is construed as a single continuous, recognized motion. The ~10 Hz cycle governs attentional selection and conscious perceptual updating, not motion detection itself. Nothing is added to the input between the left and right panels; the continuity is constructed. The animation is provided as Supplementary Video S1 (attention_sampling_10hz.mp4), included as an ancillary file with this preprint and viewable at* https://umzeit.com/videos.

Eye movements recapitulate the same progression (Figure 4). The box jellyfish has no eye muscles, yet its swimming contractions refresh the retinal image, a strategy comparable to fixational eye movements (Bielecki et al., 2013); it is an analogue in a separate lineage, not an ancestor. In the lamprey, at the base of the vertebrates, the vestibulo-ocular and optokinetic reflexes hold the image still, and saccades are already present as the fast phases of nystagmus (Wibble et al., 2022). The saccade-and-fixate pattern arose early in fish, where saccades first served to re-center the eye as the fish turned; from teleosts onward, some species also use them to target objects (Land, 2015, 2019). Smooth tracking with the eyes alone, continuous and predictive, is probably confined to primates (Land, 2015). Across these steps, gaze moves from refreshed still frames to stabilized frames, to intermittent sampling, to continuous pursuit.

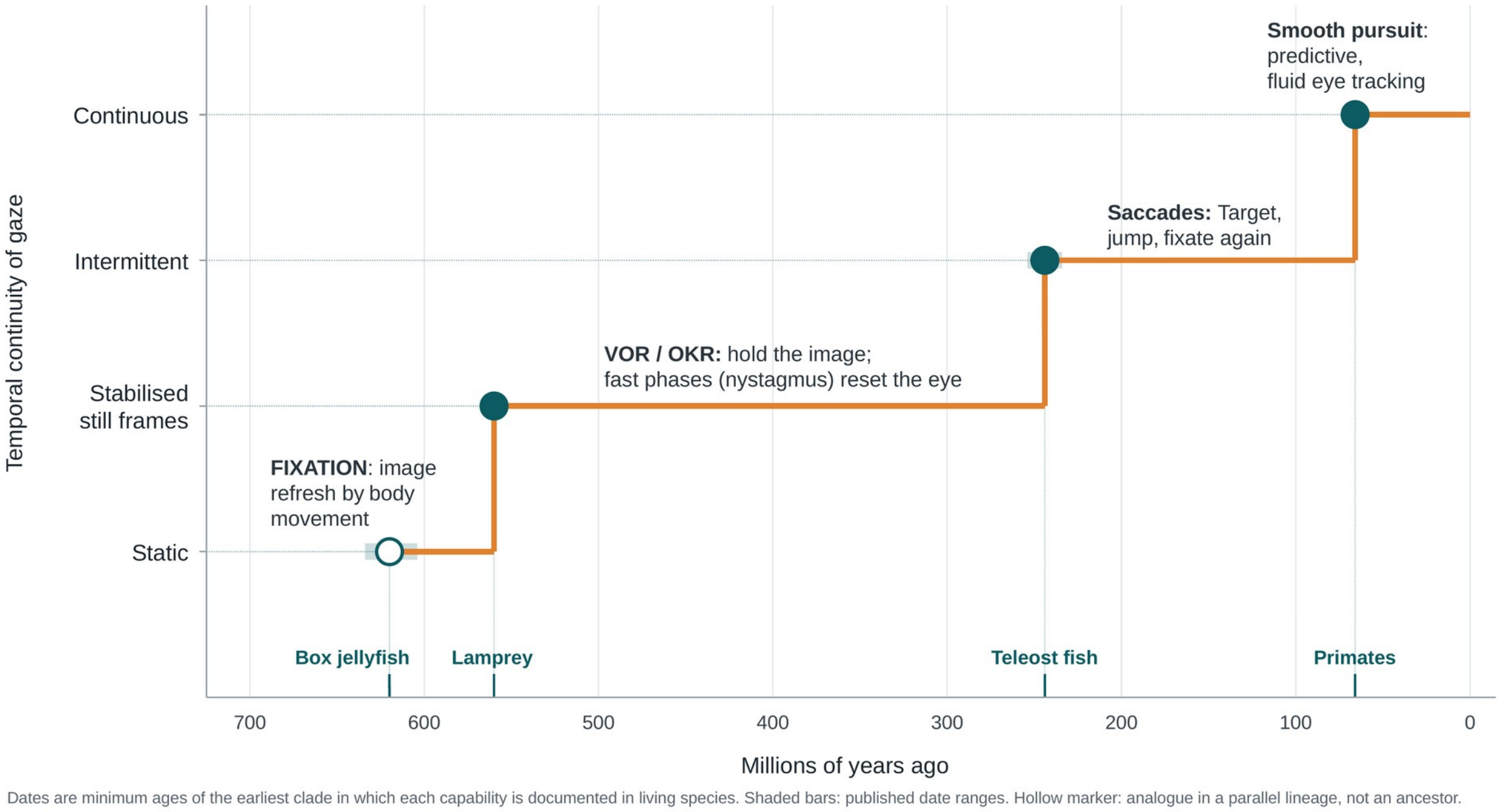

**Figure 4. Eye-movement evolution as a progression from still frames to continuous tracking. The box jellyfish (hollow marker) refreshes its retinal image by body movement, a strategy comparable to fixation (Bielecki et al., 2013); it is an analogue in a separate lineage, not an ancestor. Gaze stabilization (VOR/OKR) with saccades in the form of nystagmus fast phases is present in the lamprey (Wibble et al., 2022). Saccades directed to targets appear in some teleost fish (Land, 2015, 2019). Smooth pursuit with the eyes alone is probably confined to primates (Land, 2015). Dates are minimum ages of the earliest clade in which each capability is documented in living species, not the moment it evolved (Peterson and Butterfield, 2005; Grillner and Robertson, 2016; Qi et al., 2024; dos Reis et al., 2018); shaded bars mark published date ranges.**

This process is also built, consolidated and retuned offline. Sleep-dependent consolidation sharpens the predictive sensorimotor timing described here (Walker et al., 2002), and sleep loss desynchronizes it. That mechanism is the subject of Umzeit II, *REM Attention Reset*.

## Time Frame of 2.5 Seconds: The Stretch of Now

Continuity of motion is constructed within a window of about 100 ms. Is the experienced present built on the same scale? The evidence indicates a second, longer window. James (1890) described a specious present (Table 2), a short block of time felt as “now” rather than a point. Wittmann (2011) distinguishes three levels: a functional moment of milliseconds that sets simultaneity and order; an experienced moment, based on temporal integration of up to a few seconds, that gives the impression of nowness; and a longer mental presence held by working memory. Pöppel (1997, 2009) assembled converging evidence for the middle level. Durations up to 2–3 s are reproduced almost exactly, and longer ones are shortened; ambiguous figures such as the Necker cube reverse after about 3 s; the mismatch response to a deviant tone is largest when tones are 3 s apart; and spoken phrases, musical motifs and lines of verse fall into units of up to about 3 s. Naturalistic vision shows the same window: movie clips scrambled in segments become markedly harder to follow once the segments reach 2–3 s (Fairhall et al., 2014).

The window is not confined to perception or to humans. In three non-industrialized cultures (Yanomami, Himba and Trobriand Islanders), 93% of 1,542 small action units lasted 2–3 s (Feldhütter et al., 1990). Human behavior is segmented into action units of a few seconds, as is the behavior of other primates and mammals, with similar segments in planning, perception and speech (Schleidt and Kien, 1997). Movement patterns in six mammalian species from three non-primate orders averaged about 3 s, with no difference among species, which suggests an ancestral mammalian mechanism rather than a primate one (Gerstner and Goldberg, 1994). Whether the unit extends to birds, fish or invertebrates has not been tested.

The window is stable through childhood and depends on intact cortex. Children aged 6–7, 9–10 and 13–14 years all reproduced durations of about 2 s correctly and under-reproduced those longer than 2.5 s (Szelag et al., 2002), although the span over which they group the beats of a metronome continues to lengthen until early adolescence (Szelag et al., 1998). Patients with cortical lesions reproduced durations shorter than 2–3 s with reasonable accuracy, and those with right-hemisphere lesions were impaired beyond that range (Kagerer et al., 2002).

Why should prediction be limited to this span? The Umzeit series places the temporal interval of our present “Now” as a target for scientific investigation. Ghajar and Ivry (2009) proposed a time frame of about 2.5 s within which moment-to-moment prediction minimizes variability. Beyond that span, timing becomes variable and effortful. In synchronization tapping, anticipation is automatic, with a constant error, at intervals of 0.45–1.5 s; at 1.8–3.6 s it depends on attention and its error grows with the interval; and at 6 s almost all taps are reactive rather than anticipatory (Miyake et al., 2004).

Preparatory activity begins 2–3 s before an action, and the lateral cerebellum is recruited about 3 s before a self-initiated movement (Hülsmann et al., 2003); a neuronal trace of the temporal pattern of somatosensory input remains in cerebellar circuits for 2–4 s (Tesche and Karhu, 2000).

The same span is built into the measurement of predictive timing. In circular visual tracking the target completes one cycle every 2.5 s (0.4 Hz), and gaze–target synchronization measured this way has been used to screen for concussion and changes systematically from childhood to old age (Maruta et al., 2010, 2013, 2017b). It is hypothesized that the Now is the span over which the cerebellar timing scaffold can hold a prediction with useful precision: about 25 of the ~100-ms present-past samples described above, interpolated into one present. Beyond it, events are no longer anticipated together; they are remembered and compared, to be continued in Umzeit V, *How Long Is Now?*

## What Is Next for Temporal Continuity?

What comes next for temporal continuity is decided in childhood. It is hypothesized that from birth to puberty the developing cerebellum learns the spatial and temporal constraints of the outside world—the *Umwelt* (von Uexküll, 1934/1992)—where an object will be and when it will arrive, by interacting with that world again and again, and that play is the form this interaction takes. Each repetition reduces the variability of the interaction, and the reduction is laid down in granule-cell connectivity as the timing framework for predictive interaction (Hedges et al., 2013). Each child calibrates to the cadence of the world it grows up in. *Umwelt* is von Uexküll’s term for the world as a particular animal perceives and acts on it, “my space”; *Umzeit*, “my time”, is its temporal counterpart, and it is this timing that childhood calibrates. Over many generations, slight improvements in that calibration can accumulate, carried not in genes but in the pace of movement, speech and play that each generation sets for the next. The fusion of still frames into motion in the 1830s is proposed to be one visible result.

### Development and Sensorimotor Variability Reduction

Play has the structure this learning requires. Patty-cake, catching and throwing, taking turns and jumping rope each repeat a timed interaction with a person or object whose arrival must be predicted, and each is played faster as skill grows. A child who throws stones into a puddle until the splash comes when expected is reducing the variability of the throw and sharpening the prediction of its timing (Hedges et al., 2013). The anatomy fits this timetable. Granule cells are generated in the external granular layer, which disappears by about the 11th postnatal month (Abrahám et al., 2001), so the cells are in place by the end of infancy but their connections are not: cerebellar volume keeps increasing until around puberty, peaking near 12 years in girls and 16 in boys, and the phylogenetically newest regions mature last (Tiemeier et al., 2010). The cerebellum passes through sensitive periods in early childhood during which disruption alters the development of the cortical circuits it connects with (Wang et al., 2014), and motor and cognitive development follow the same protracted timetable (Diamond, 2000). In rats and mice, the peak of play coincides with the final phase of cerebellar synapse formation and elimination (Byers and Walker, 1995), and among nonhuman primates, species that play more have relatively larger cerebella (Lewis and Barton, 2004).

The rhythm proposed here to pace attentional sampling matures over the same years. Peak alpha frequency rises quickly in early childhood, from 6.1 Hz at 6 months to 8.4 Hz at 5 years, and levels off in adolescence, reaching 9.7 Hz at 13 years, toward an asymptote of 10.1 Hz (Freschl et al., 2022). Over the same span the variability of gaze position during predictive visual tracking falls from age 7 into early adulthood (Maruta et al., 2017b; Figure 5). The two measures come from different samples, so the shared schedule is a parallel, not yet a within-person correlation.

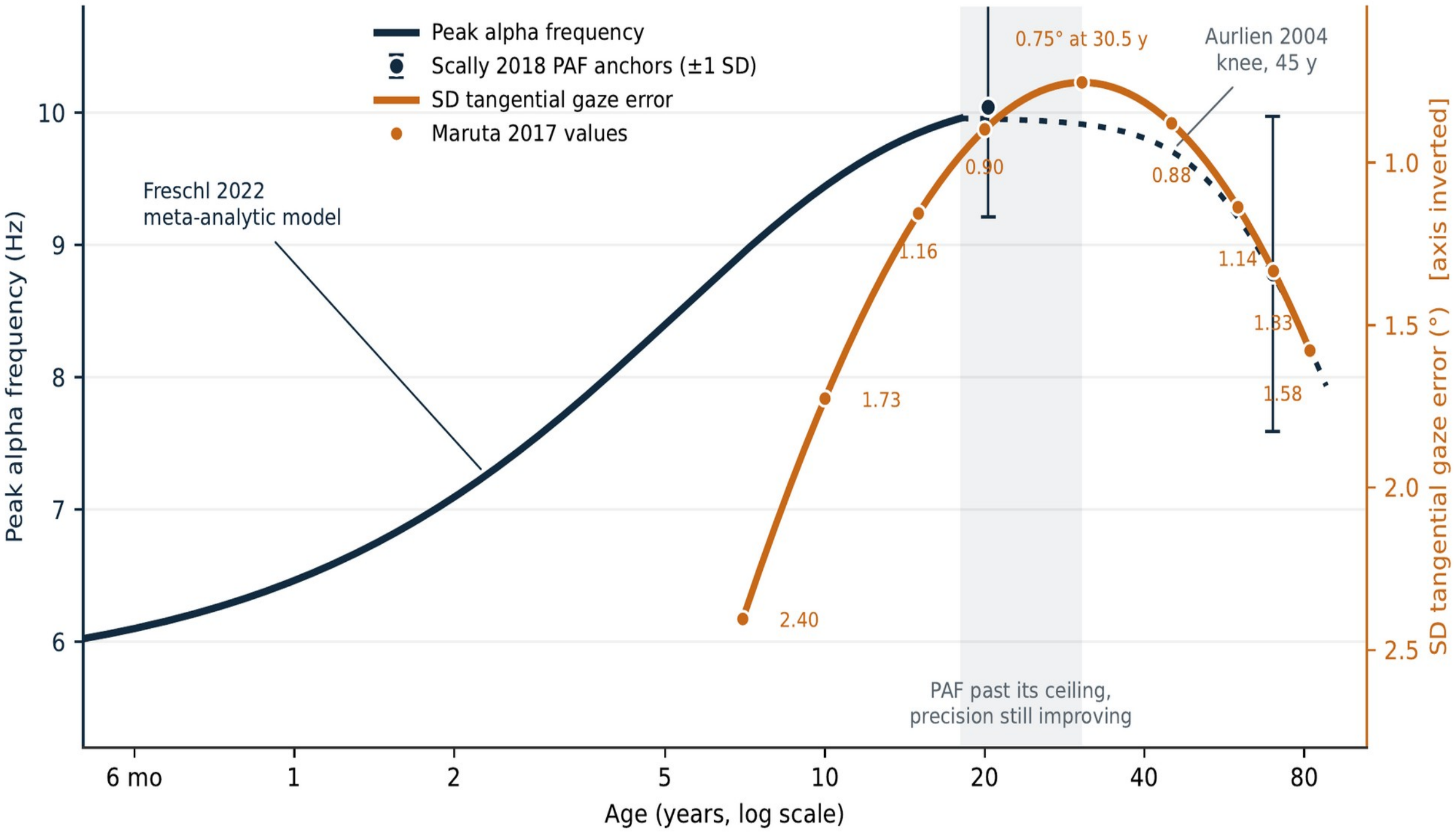

**Figure 5. Peak alpha frequency and circular-tracking precision across the lifespan, on a common log age axis with the right axis inverted so that upward is better on both. Solid PAF line: the meta-analytic model of Freschl et al. (2022) over its published 0–18-year range. Dotted PAF line: a composite adult arm, not a published model: a smooth roll-off centred on the age-45 knee of Aurlien et al. (2004) (n = 4,651, 0–100 years), continuous with the Freschl model at 18 years and scaled to pass through the 69.8-year anchor of Scally et al. (2018) (anchors 10.04 ± 0.83 Hz at 20.3 years and 8.78 ± 1.19 Hz at 69.8 years). Its asymptotic slope is −0.47 Hz per decade, against the −0.54 Hz per decade estimated with spectral parameterization (FOOOF) by Pérez-Elvira et al. (2026) in 81 adults aged 52–87. Orange markers: SD of tangential gaze error evaluated from the published quadratic fit of Maruta et al. (2017b) at 7, 10, 15, 20, 30.5, 45, 60, 70 and 82 years, over their 7–82-year range (adjusted $R^2$ 0.174–0.195: a fit, not a narrow prediction). Shaded band: PAF has passed its ceiling while tracking precision is still improving, the two turning points lying about 12 years apart. The two measures come from different samples; no study has measured both in the same subjects.**

The reduction in variability can be followed through childhood. The precision of predictive visual tracking improves until adulthood (Maruta et al., 2017b). Preferred movement tempo slows steadily across the life span, and the range of rates to which children can synchronize is narrower than in young adults (McAuley et al., 2006). The window that binds events into a perceptual present lengthens from about 2.2 s at 9–10 years to about 3 s at 13–14 (Szelag et al., 1998; Pöppel, 1997).

Motion vision matures on a similar course: the largest frame-to-frame displacement still seen as apparent motion grows from about 0.3° in infants of 12–28 weeks to about 2° in adults (Wattam-Bell, 2009), sensitivity to global and biological motion improves until about 14 years (Hadad et al., 2011), and anticipating where an object will reappear after a cut is rare in infants, slow at 4 years and routine in adults (Kirkorian and Anderson, 2017).

## Motion Perception Evolution in Humans

Flip books and zoetropes could have been made centuries earlier, yet frame-based animation began only with the stroboscopic discs and drums of the early 1830s (Wade, 2016); earlier rotating lanterns moved painted figures through space rather than breaking a movement into phases to be fused. Paleolithic artists drew animals with extra legs or heads to convey movement (Azéma and Rivère, 2012), but there is no evidence that these figures were seen to move, for example under flickering torchlight; they convey the idea of movement in a single image, a device painting took up again only in Duchamp’s *Nude Descending a Staircase, No. 2* of 1912. Why did seeing motion in still frames arrive so late? Two centuries are too short for genetic change. On the present hypothesis, frame fusion became possible once a generation had grown up under a cadence fast enough, and with interaction precise enough, to bind successive frames into one movement.

Motion between nearby, brief frames needs no experience. MT neurons respond to sampled motion with thresholds that match perception (Newsome et al., 1986); apparent motion depends on the interval from one frame onset to the next (Kahneman, 1967), within about 40 ms for the fast mechanism (Baker and Braddick, 1985); and people treated late for congenital blindness used motion to parse scenes at once, months before static cues became useful (Ostrovsky et al., 2009).

The brain also gates gaps of its own making. Saccades sample vision several times a second, yet vision is continuous, because corollary discharge announces each gap and predicts its timing and landing point (Sommer and Wurtz, 2008; Melcher and Colby, 2008). Frames supplied by the world carry no such signal, so gating them, by suppressing the blank and the jump and predicting the next frame, must be learned. Adults who had never seen film understood motion within a shot but linked shots across cuts poorly, in proportion to their experience (Schwan and Ildirar, 2010; Ildirar and Schwan, 2015), and showed no Kuleshov effect, in which a neutral face takes on the meaning of the adjacent shot (Ildirar and Ewing, 2018). Such binding relies on slower, attention-based tracking with a temporal limit near 3 Hz (Cavanagh, 1992; Lu and Sperling, 1995), and it is trainable (Ball and Sekuler, 1982; Green and Bavelier, 2003).

Short-form video, with clips of seconds replaced by a swipe (Montag et al., 2021), is the fastest cadence so far, and today’s children are calibrating to it. Heavier use is associated with poorer sustained attention and inhibitory control (Nguyen et al., 2025), yet after 30 min of viewing, fast reactive switching was intact while slower, prepared switching was impaired (Luo et al., 2025), consistent with attention tuned toward rapid binding at a cost to sustained attention. Children who grow up with such media should therefore bind across cuts faster, show a shorter attentional blink, as action-video-game players do (Green and Bavelier, 2003), and fuse drawn frames over larger jumps and longer intervals than their parents did at the same age. The decisive test, not yet done, is whether people with no exposure to frame-based media fuse a zoetrope or flip book as readily as those who grew up with them.

Cerebellar lesions impair the perception of global motion and degrade its cortical representation even though visual cortex is intact (Nawrot and Rizzo, 1995; Händel et al., 2009); the posterior cerebellum is engaged when observers predict when an occluded moving object will reappear (O’Reilly et al., 2008); and cerebellar patients misjudge intervals as well as producing them poorly (Ivry and Keele, 1989). Predicting when the next frame will arrive, and where, is a timed prediction of exactly this kind.

The next step for temporal continuity may not be learned at all but supplied by an interface coupled to the brain, a question left for later reports in this series.

## Questions for Future Investigation

Answers to the following questions could test the framework proposed here:

### Prediction and the Timing Substrate

- Does cerebellar granule-cell number, or cerebro-cerebellar connectivity, predict the precision of temporal prediction across species when continuity is measured by one method at matched timescales?
- Does the ordinal capability index survive replacement by a measured, cross-species count of concurrently coordinated sensorimotor channels?
- At matched accuracy, does greater trial-to-trial timing variability carry a higher metabolic cost?

- Does attending to a timed interaction reduce trial-to-trial variability in gaze–target synchronization, and is that reduction lost after cerebellar damage?
- Does tracking variability rise more steeply with target frequency after cerebellar damage than in healthy controls?

### Sampling and Interpolation

- Are sampling rate and attentional selection one clock or two?
- Does individual alpha frequency predict the precision of interpolation in continuous visual tracking?
- Do cerebellar lesions degrade interpolation across the ~100-ms gap between samples while leaving detection intact?

### The Stretch of Now

- Is the ~2.5-s window a limit on the precision of prediction or on the duration of preparation?
- Does the window extend to birds, fish or invertebrates?
- Can variability in 0.4-Hz circular tracking serve as a measure of the Now in an individual?

### Development and Exposure

- Does the range over which drawn frames fuse into motion widen with age and with exposure to frame-based media?
- Does learning to fuse frames include learning to suppress the blank interval between them, and does it track the cadence of movement a child grows up with?
- Do the amount and tempo of play before puberty predict cerebellar connectivity and the precision of predictive timing after puberty?
- Do people with no exposure to frame-based media fuse a zoetrope or flip book as readily as those who grew up with them?
- Do children who watch short-form video heavily bind across cuts faster and show a shorter attentional blink?
- Do today’s children differ from children of the same age tested decades ago on the same timing tasks?

## Summary

Sensing is delayed and sampled; the world is not. Nervous systems did not scale up in order to react faster but in order to anticipate. Read across grades of organization, from the six basic behaviors of a nerve net to the concurrent repertoire of a human, the record is of one problem solved at increasing difficulty. Every capability an animal adds must be held in time with every other, so coordination load grows combinatorially while sensory input remains delayed and discretely sampled. The cerebellar granule layer, an expansion-recoding scaffold that supplies a high-dimensional temporal basis, is the solution on which evolution converged, independently in the insect mushroom body and again in vertebrates, where it became a dedicated organ, and it has been progressively coupled to the forebrain through cerebro-cerebellar loops. Its behavioral output is smoothness.

**What is well established:** the uniform cerebellar granule-cell architecture and its role in adaptive forward models; expansion-recoding theory of the granule layer; the steep, coordinated scaling of cerebellar and cortical neuron numbers and the disproportionate expansion of the lateral cerebellum in apes and humans; increased variability of explicitly timed movement after cerebellar damage; rhythmic ~10-Hz perceptual sampling with predictive interpolation, corollary discharge and motion extrapolation in vision; and gaze–target synchronization during continuous tracking as a quantitative readout of predictive timing.

**What is interpretive:** the unifying claim that one predictive-interpolation computation, identified here as attention, underlies movement, perception and thought, and that its evolutionary trajectory is the trajectory of temporal continuity. This is the most parsimonious reading of the evidence, not a settled identity. Also interpretive are the proposals that attention, through the cerebellum, works by reducing the variability of sensorimotor interaction, and that play from birth to puberty builds the granule-cell connectivity on which predictive interaction is timed. The continuity and capability indices of Figure 1 are ordinal constructs, and the taxa are contemporary tips arranged by grade, not one ancestral line.

An organism’s purpose is to interact with a moving world that does not wait. Neurons and their cephalization evolved to bridge this temporal gap by prediction. As the organism’s functions grew, so did the need for more neurons and parallel predictive processes to coordinate sensory and motor functions to produce smooth output. Attention is this process: predictive interpolation across a fragmented present-past into a single coherent 2.5-second present. On that view, readiness, attention, coordination and clear thinking are not four qualities but one measurable quantity: the temporal precision with which a predictive brain binds a growing repertoire into a smooth present-past, which can be degraded by developmental error, injury, degeneration and sleep fatigue.

***The present is not perceived. It is predicted and constructed by attention.***

This is the first Umzeit (my Time) hypothesis that lays the groundwork for the need for REM Reset sleep, Umzeit II, Consciousness- the Time Buffer, Umzeit III, Disorders of Adaptive Timing in Umzeit IV and How Long Is Now?, Umzeit V.

# Author Contributions

J.G. conceived the hypothesis, developed the framework, constructed the indices and figures, and wrote the manuscript. Use of AI: Claude (Anthropic), an AI assistant, was used under the author’s direction for literature searching, verification of citations against PubMed and Scite, drafting and editing of text, reference formatting, and preparation of figures. The author reviewed, revised and approved all content and takes full responsibility for the manuscript. The AI tool is not an author.

# Funding

The author received no specific funding for this work.

# Conflict of Interest

The author is a shareholder in NeuroSync. The author declares no other competing interests.

# Data and Code Availability

This is a hypothesis and synthesis article that is evidence-based; no new empirical data were generated. All published anchors used to construct Table 1 are cited in the text. The continuity index and capability index are ordinal constructs whose construction rules are stated in full in the section Construction of the Capability Index and in Table 1, and the plotted values are reproduced there, so that Figure 1 can be regenerated from the manuscript alone.

# Supplementary Material

Supplementary Video S1 (attention_sampling_10hz.mp4): animation of ~10 Hz discrete sampling and predictive temporal interpolation, from which the still frame in Figure 3 is taken. Available at https://umzeit.com/videos.

# License